%% file: ms.tex
\pdfoutput=1

\RequirePackage[l2tabu,orthodox]{nag}

\documentclass[11pt,letterpaper,reqno,oneside]{article}

\input{preamble.tex}

\title{\scshape Forward induction in bargaining\thanks{I am grateful for comments from Nageeb Ali and Augustus Smith.}}

\author{%
Ludvig Sinander \\
University of Oxford}

\date{30 December 2026}

\makeatletter
	\AtBeginDocument{ \hypersetup{
		pdftitle = {Forward induction in bargaining},
		pdfauthor = {Ludvig Sinander}
		} }
\makeatother

\begin{document}

\maketitle

\begin{abstract}
	In bargaining, a player may seek to `signal strength' through aggressive behaviour. Economists have modelled this as a player signalling her exogenous type (`acting crazy'). But is it not more naturally understood as signalling endogenous strategic intent (`I intend to play hardball, making it in your interest to concede')? This is an instance of forward induction, in a complete-information game. In this essay, I offer a perspective on complete-information forward induction in bargaining and discuss the (only) two papers which have considered it, namely \textcite{Dekel1990,Friedenberg2019}. My main contribution is a simple, `teachable' version of Dekel's main result in which `forward induction' is formalised using the textbook Cho--Kreps (\citeyear{ChoKreps1987}) intuitive criterion.
\end{abstract}

\section{Introduction}
\label{sec:intro}

An important aspect of bargaining is that a player may seek to `signal strength' by rejecting reasonable offers or making unreasonable demands.

The `reputational bargaining' literature following \textcite{AbreuGul2000} studies a particular formalisation of this idea, in which each player has an exogenous type which is either rational or `committed'.%
	\footnote{This bargaining model may be traced to \textcite[section~8.8]{Myerson1991}. The `committed types' formalism is due to \textcite{KrepsWilson1982,MilgromRoberts1982}.}
A committed type behaves mechanically and, typically, aggressively, by making only stingy offers and accepting only generous offers. In short, this literature formalises the primitive `signalling strength' idea as `signalling exogenous type', with types being fixed bargaining `postures'.%
	\footnote{\label{footnote:signal_pref}An older literature studies signalling through offers when types capture privately known \emph{preferences} \parencite[e.g.][]{Rubinstein1985,GrossmanPerry1986barg,AdmatiPerry1987}.}

This modelling device is elegant and tractable, and yields plausible results, but it is arguably unsatisfactory from a conceptual point of view. It is more natural, in my view, to interpret `signalling strength' as signalling \emph{endogenous strategic intent} (not exogenous type). That is, by rejecting reasonable offers or making unreasonable demands today, I hope to persuade you that I am expecting to obtain a favourable deal tomorrow, making it in your interest to make big concessions (to avoid deadlock). This is an instance of \emph{forward induction,} in a complete-information game.%
	\footnote{Forward induction can of course also be applied to \emph{incomplete}-information games in which types capture privately known preferences, e.g. signalling games or the bargaining models mentioned in \cref{footnote:signal_pref}.}

Besides being arguably more natural, this formalisation has the advantage of simplicity: ceteris paribus, Occam's razor dictates that we should prefer an account of `signalling strength' which does not require enriching the model with exogenous types. On the other hand, forward induction is notoriously fiddly, in contrast with the remarkably tractable Abreu--Gül model.

The first (and almost only) paper to explore a complete-information forward-induction formalisation of `signalling strength' in bargaining is \textcite{Dekel1990}. He studies a two-period version of the \textcite{Nash1953} demand game, which is in a sense the simplest model that is rich enough to capture forward induction (obviously one period would not be enough). His main result characterises the set of Pareto-efficient payoff pairs which arise from subgame-perfect equilibria that are consistent with forward induction. One upshot is that this set is empty if players are patient enough, showing that the incentive to `signal strength' may produce costly delays. (The paper also contains a result about the three-period case, which I discuss in my conclusion.)

The formalisation of `forward induction' employed by \textcite{Dekel1990} is strategic stability \parencite{KohlbergMertens1986}. This concept is well motivated but relatively difficult to understand and use. In this essay, I show that the result remains true if `forward induction' is formalised using the textbook intuitive criterion \parencite{ChoKreps1987} rather than stability. This makes for a transparent and instructive proof, perhaps shedding new light on the result.

Besides this modest contribution to `teachability', this essay offers a perspective on complete-information forward induction in bargaining and a review of the literature. In particular, I briefly compare \textcite{Dekel1990} with \textcite{Friedenberg2019}, the only other paper (that I know of) which pursues a complete-information forward-induction account of `signalling strength' in bargaining. (The two papers do not discuss each other.)

\section{Literature}
\label{sec:lit}

The idea of forward induction first emerged in \textcite{Pearce1984,Rubinstein1985,KohlbergMertens1986},%
	\footnote{There is a precedent in \textcite[][p.~476]{Grossman1981}.}
and has been formalised in a number of different ways. By far the most popular formalisation is the intuitive criterion \parencite{ChoKreps1987}, whose definition is tailored to signalling games.%
	\footnote{Other formalisations of forward induction tailored to signalling games include \textcite{BanksSobel1987,MailathOkunoFujiwaraPostlewaite1993,FudenbergHe2018,ClarkFudenberg2021,Reny2026}. There are also concepts tailored to cheap-talk games, e.g. \textcite{Rabin1990,MatthewsOkunoFujiwaraPostlewaite1991,Farrell1993,ChenKartikSobel2008}.}
One observation which I make in this essay is that the intuitive criterion and the underlying notion of equilibrium dominance are applicable beyond signalling games; I am not sure how novel this point is. Other formalisations of forward induction include the NWBR criterion \parencite{KohlbergMertens1986}, iterated admissibility, extensive-form rationalisability and related concepts \parencite[e.g.][]{Pearce1984,Battigalli1997,BattigalliSiniscalchi2002}, and the outside-option criterion of \textcite{Vandamme1989}. Solution concepts designed to satisfy forms of `forward induction' include strategic stability and its variants%
	\footnote{See \textcite{KohlbergMertens1986,Mertens1989,Mertens1991,Hillas1990,GovindanWilson2008,Dilme2024}.}
and various modifications of sequential equilibrium.%
	\footnote{E.g. \textcite{McLennan1985,Cho1987,GrossmanPerry1986,Reny1992,GovindanWilson2009}.}

To my knowledge, the only two papers which study complete-information forward induction in bargaining are \textcite{Dekel1990} and \textcite{Friedenberg2019}. These papers differ both in which game-theoretic model of bargaining is employed and in how `forward induction' is formalised: Dekel considers a two-period version of the \textcite{Nash1953} demand game and employs Kohlberg--Mertens stability, while Friedenberg studies the alternating-offers model of \textcite{Stahl1972,Stahl1977,Rubinstein1982} and uses an epistemic concept due to \textcite{BattigalliSiniscalchi2002} that is closely related to extensive-form rationalisability. Significantly, stability refines subgame-perfection,%
	\footnote{This is true in the game which Dekel studies, but not in general: there exist games with stable outcomes that are not subgame-perfect \parencite[][section~3.5]{KohlbergMertens1986}.}
which in turn refines Friedenberg's epistemic solution concept, meaning that Dekel studies a \emph{subset} of the (many) subgame-perfect equilibria of the two-period Nash demand game, while Friedenberg studies a \emph{superset} of the (famously singleton) set of subgame-perfect equilibria of the Ståhl--Rubinstein model.

Both papers address the `puzzle' that game-theoretic models of bargaining tend to predict efficient outcomes (in particular, immediate agreement), proposing to explain inefficiency by appeal to forward induction alone, rather than by enriching the model (e.g. with exogenous types). There is arguably no puzzle to resolve in Dekel's two-period Nash demand game, because this game has many inefficient subgame-perfect equilibria.%
	\footnote{In pure strategies. Even the original one-period Nash demand game has many inefficient equilibria, though `most' of these are in mixed strategies \parencite[see][section~7.5]{Vandamme1991}.}
What Dekel shows is that when players are patient, forward induction eliminates the efficient equilibria. There \emph{is} a `puzzle' in the Ståhl--Rubinstein model, whose unique subgame-perfect equilibrium is efficient.%
	\footnote{The puzzle is perhaps not that puzzling: it is an artefact of the Stackelberg-style timing of the Ståhl--Rubinstein model. Contrast with the (one- or two-period) Nash demand game.}
Friedenberg's argument is that there are plausible outcomes besides the subgame-perfect one, and that some of these are inefficient.

One can directly compare Dekel's and Friedenberg's results, though it is perhaps not very informative. Two players seek to split a unit pie. Suppose that a pie slice of size $x \in [0,1]$ obtained in period $t \in \N$ is worth $\delta^{t-1} x$, and consider only efficient outcomes: immediate agreement on some non-wasteful split $(x,1-x)$ of the pie. Dekel predicts $\delta < x < 1-\delta$ if there are two periods, and merely $0 < x < 1$ in a three-period example. Friedenberg predicts $x=1-\delta$ for two periods and $1-\delta \leq x \leq 1-\delta+\delta^2$ for infinitely many periods.

Further afield, \textcite{SmithStacchetti2005} introduce and study `aspirational equilibria' in a bargaining model: these are Markov perfect equilibria whose state variables are the two players' expected discounted payoffs (their `aspiration values'). Aspirational equilibrium is a `forward-looking' refinement (of subgame-perfection), so has some of the flavour of forward induction.%
	\footnote{This flavour was explicitly highlighted in an earlier version of the paper \parencite{Smith1998}.}

The above discussion covers applications of forward induction to complete-information models of `pure' bargaining. Other papers have studied how bargaining is shaped via forward induction by observable pre-bargaining choices, such as money-burning,%
	\footnote{\label{footnote:burning}\textcite[][section~4]{Vandamme1989} and \textcite{BenporathDekel1992} study money-burning in the Battle of the Sexes, which is a bargaining model (there are two possible agreements, one favouring each player, and disagreement is Pareto-inefficient). See also \textcite{AveryZemsky1994,MalcomsonNorman2026a,MalcomsonNorman2026b}.}
investment,%
	\footnote{See \textcite{EllingsenJohannesson2000,EllingsenJohannesson2004}. \textcite{Troger2002,EllingsenRobles2002} give `evolutionary' results, but with a forward-induction interpretation.}
or earlier bargaining.%
	\footnote{\textcite[][section~5]{Vandamme1989}, \textcite[][section~7]{Osborne1990} and \textcite[][section~7]{Alnajjar1995} study repeated Battle of the Sexes, which is a bargaining model, as noted in \cref{footnote:burning}.}

\section{Intuitive-criterion version of Dekel's main result}
\label{sec:dekel}

In this section, I review Dekel's two-period Nash demand game and the Cho--Kreps intuitive criterion, and then present and prove a version of Dekel's main result in which the intuitive criterion (rather than Kohlberg--Mertens stability) serves as the formalisation of `forward induction'.

\subsection{Model}
\label{sec:dekel:model}

In the \textcite{Nash1953} demand game, there are two players and a divisible pie of size 1. A pie slice of size $x \in [0,1]$ is worth $U_i(x)$ to player~$i$, where $U_i : [0,1] \to \R$ is continuous, strictly increasing, and concave. Without loss of generality, normalise $U_i(0)=0$ and $U_i(1)=1$. The players make simultaneous claims $(x_1,x_2) \in [0,1]^2$ on the pie. If their claims are compatible ($x_1+x_2 \leq 1$), then the players obtain their claims, earning payoffs $\left( U_1(x_1), U_2(x_2) \right)$. If not, then the players get nothing, earning payoffs $(0,0)$.

We can equivalently describe this model in utility terms: let
\begin{equation*}
	B \coloneqq \left\{ \bigl(U_1(x_1),U_2(x_2)\bigr) :
	(x_1,x_2) \in [0,1]^2,
	x_1 + x_2 \leq 1 \right\} \subseteq [0,1]^2 
\end{equation*}
denote the (non-empty, compact and convex) set of feasible payoff pairs, and let $f : [0,1] \to [0,1]$ be its (continuous, strictly decreasing, onto, concave) frontier, i.e. 
\begin{equation*}
	f(u_1) \coloneqq \sup\left\{ u_2 : (u_1,u_2) \in B \right\}
	\quad \text{for each $u_1 \in [0,1]$.}
\end{equation*}
\textcite{Nash1953} has the players make \emph{utility} demands $(u_1,u_2) \in [0,1]^2$, earning payoffs $(u_1,u_2)$ if $(u_1,u_2) \in B$ and $(0,0)$ otherwise. \textcite{Dekel1990} has players submit suggestions $(s_1,s_2) \in [0,1]^2$ for how much utility player~1 should get, earning payoffs $\left(s_1,f(s_2)\right)$ if $s_1 \leq s_2$ and $(0,0)$ otherwise.

We may coarsen the Nash demand game by only allowing players to make suggestions $s_i$ belonging to $S$, where $S$ is a given non-empty subset of $[0,1]$. Call this the `Nash $S$-demand game'. Note that $(s,s)$ is a pure-strategy Nash equilibrium for each $s \in S$. (The role of $S$ will be discussed in \cref{sec:dekel:result} below. The spirit of the coarsening is that $S$ should be `rich', so that players are not significantly constrained in what they can suggest.)

Dekel's (\citeyear{Dekel1990}) model is the following two-period version of the Nash $S$-demand game. The players have discount factors $\delta_1,\delta_2 \in (0,1)$. In period~1, the players make simultaneous suggestions $(s_1,s_2) \in S^2$. If these suggestions are compatible ($s_1 \leq s_2$), then the players obtain their suggestions, earning payoffs $\left( s_1, f(s_2) \right)$. If not, then period~2 dawns: both players observe which period-1 suggestions $(s_1,s_2)$ were made, then simultaneously make new suggestions $\left(\widehat{s}_1,\widehat{s}_2\right) \in S^2$. If these are compatible ($\widehat{s}_1 \leq \widehat{s}_2$), then the players obtain their new suggestions, earning payoffs $\left( \delta_1 \widehat{s}_1, \delta_2 f\left(\widehat{s}_2\right) \right)$. If not, then the players get nothing, earning payoffs $(0,0)$.

Dekel defines a pure strategy of player~$i$ to be a pair $(s_i,t_i)$, where $s_i$ belongs to $S$ and $t_i$ is a map $S \to S$. The interpretation is that player~$i$ suggests $s_i$ in period~1, and in case this suggestion is incompatible with player~$(3-i)$'s period-1 suggestion $s_{3-i}$ (i.e. $s_1 > s_2$), player~$i$ suggests $t_i(s_{3-i})$ in period~2.%
	\footnote{On Dekel's definition, a strategy of player~$i$ does not specify how player~$i$ would respond in period~2 to a period-1 deviation by herself. This is harmless; it amounts to working with what \textcite[][section~2.4]{Myerson1991} calls `(a redundant parametrisation of) the purely reduced normal representation'.}

Dekel's main result characterises the set of Pareto-efficient payoff pairs which arise from subgame-perfect equilibria $\bigl( (s_1^*,t_1^*), (s_2^*,t_2^*) \bigr)$ that are consistent with forward induction. Pareto-efficiency requires that $s_1^*=s_2^*$ (immediate agreement on a non-wasteful split of the pie). `Forward induction' is captured by strategic stability \parencite{KohlbergMertens1986}.

I propose instead to formalise `forward induction' via the familiar intuitive criterion \parencite{ChoKreps1987}, whose definition I next review.

\subsection{The intuitive criterion}
\label{sec:dekel:intuitive}

\textcite{ChoKreps1987} defined equilibrium dominance and the intuitive criterion specifically for signalling games, but these concepts also apply straightforwardly to Dekel's two-period Nash $S$-demand game, as follows.

\begin{definition}
	\label{definition:eqm_dom}
	Let $\sigma^* = \bigl( (s^*,t_1^*), (s^*,t_2^*) \bigr)$ be a Pareto-efficient subgame-perfect equilibrium of the two-period Nash $S$-demand game with frontier $f$ and discount factors $\delta_1$ and $\delta_2$. An alternative strategy $(s_1,t_1)$ of player~1 is \emph{$\sigma^*$-equilibrium-dominated} if and only if either (i)~$s_1 < s^*$ or (ii)~$s_1>s^*$ and $\delta_1 t_1(s^*) < s^*$. Similarly, an alternative strategy $(s_2,t_2)$ of player~2 is \emph{$\sigma^*$-equilibrium-dominated} if and only if either (i)~$s_2 > s^*$ or (ii)~$s_2<s^*$ and $\delta_2 f(t_2(s^*)) < f(s^*)$. 
\end{definition}

The short summary of this definition is that a deviation $(s_1,t_1)$ of player~1 is equilibrium-dominated if and only if no matter how player~2 responds (in period~2) to the deviation, player~1 earns a payoff strictly lower than her equilibrium payoff $s^*$ (earned by sticking to her equilibrium strategy $(s^*,t_1^*)$).

In more detail, a deviation to $(s_1,t_1)$ makes no difference if $s_1 = s^*$. If $s_1 < s^*$, then agreement is reached in period~1 and player~1's payoff is $s_1$, strictly worse than her equilibrium payoff $s^*$. If instead $s_1>s^*$, then no agreement is reached in period~1, so the best-case scenario for player~1 is that player~2's period-2 suggestion is compatible with player~1's own period-2 suggestion, $t_1(s^*)$. The case `$s_1>s^*$ and $\delta_1 t_1(s^*) < s^*$' is the one in which even in this best-case scenario, player~1's deviation payoff $\delta_1 t_1(s^*)$ is strictly worse than her equilibrium payoff $s^*$. (The omitted case `$s_1>s^*$ and $\delta_1 t_1(s^*) \geq s^*$' is \emph{not} a case of equilibrium dominance, since in this case player~1 \emph{does} weakly gain from the deviation in the best-case scenario.)

By a \emph{conjecture,} I shall mean a probability distribution $\mu \in \Delta(S)$ over suggestions, interpreted as a player's subjective belief about which suggestion her opponent will make. What matters in Pareto-efficient equilibria of the two-period Nash $S$-demand game is which conjecture player~$3-i$ holds about what player~$i$'s period-2 suggestion will be following an (unexpected) period-1 deviation by player~$i$: in particular, a deviation leading to incompatibility in period~1 ($s_1>s_2$), so that period~2 dawns.

The intuitive criterion disciplines these conjectures by requiring player~$3-i$ to believe, whenever possible, that the deviation which she observed was not irrational: rather, player~$i$ expected weakly to improve her payoff by deviating. Formally, whenever possible, player~$3-i$ must believe that player~$i$'s deviation strategy is \emph{not} equilibrium-dominated, and her period-2 suggestion $t_{3-i}^*(s_i)$ must accordingly be a best reply to some conjecture which is concentrated on suggestions produced by non-equilibrium-dominated strategies of player~$i$.

\begin{definition}
	\label{definition:intuitive}
	Let $\sigma^* = \bigl( (s^*,t_1^*), (s^*,t_2^*) \bigr)$ be a Pareto-efficient subgame-perfect equilibrium of the two-period Nash $S$-demand game.
	For each $i \in \{1,2\}$ and $s \in S$, let $\Sigma_i(\sigma^*,s)$ denote the set of all strategies $(s_i,t_i)$ of player~$i$ which satisfy $s_i=s$ and are \emph{not} $\sigma^*$-equilibrium-dominated.
	The equilibrium $\sigma^*$ satisfies the \emph{intuitive criterion} if and only if
	\begin{itemize}
	
		\item for any $s>s^*$ such that $\Sigma_1(\sigma^*,s)$ is non-empty, $t_2^*(s)$ is a best reply (in the subgame following $(s,s^*)$ having been played in period~1) to some conjecture $\mu^s \in \Delta(S)$ that is supported on actions $\widehat{s}_1 \in S$ such that $t_1(s^*) = \widehat{s}_1$ for some $(s,t_1) \in \Sigma_1(\sigma^*,s)$, and
	
		\item for any $s<s^*$ such that $\Sigma_2(\sigma^*,s)$ is non-empty, $t_1^*(s)$ is a best reply (in the subgame following $(s^*,s)$ having been played in period~1) to some conjecture $\mu^s \in \Delta(S)$ that is supported on actions $\widehat{s}_2 \in S$ such that $t_2(s^*) = \widehat{s}_2$ for some $(s,t_2) \in \Sigma_2(\sigma^*,s)$.
	
	\end{itemize}
\end{definition}

The familiar interpretation is as follows. When player~2 unexpectedly deviates from $(s^*,t_2^*)$ to $(s,t_2)$ where $s<s^*$, no agreement is reached, and period~2 dawns. Player~1 has observed player~2's period-1 suggestion $s$, but does not know player~2's intended period-2 suggestion $t_2(s^*)$. What should player~1 believe about $t_2(s^*)$? The idea of forward induction is that player~1 should seek a rational explanation for player~2's deviation: player~2 deviated in the hope of a higher payoff. The intuitive criterion formalises this by requiring that if there exists a deviation strategy $(s_2,t_2)$ with $s_2=s$ that is not equilibrium-dominated (that is, if $\Sigma_2(\sigma^*,s)$ is non-empty), then player~1 should assume that player~2 has deviated to one of these non-equilibrium-dominated strategies. The practical upshot is that player~1's response, $t_1^*(s)$, should be a best reply to some conjecture supported on period-2 suggestions $\widehat{s}_2$ that are consistent with player~2 playing a non-equilibrium-dominated strategy.

\begin{remark}
	\label{remark:speech}
	One interpretation is that if player~2 were to deviate from $(s^*,t_2^*)$ by suggesting $s_2<s^*$ in period~1, then provided $\Sigma_2(\sigma^*,s_2)$ is non-empty (i.e. there exists an $\widehat{s}_2 \in S$ such that $\widehat{s}_2 \leq f^{-1}\left(f(s^*)/\delta_2\right)$), player~2 would deliver the following speech:
	\begin{quote}
		I have rejected your period-1 suggestion $s^*$ (by myself suggesting $s_2<s^*$), and this ought to convince you that I intend to suggest $\leq f^{-1}\left(f(s^*)/\delta_2\right)$ in period 2. For I would never wish to reject $s^*$ and then suggest $> f^{-1}\left(f(s^*)/\delta_2\right)$, whereas if I suggest $\leq f^{-1}\left(f(s^*)/\delta_2\right)$ then, depending on how you respond, I could end up (weakly) better off.
	\end{quote}
	The intuitive criterion requires that player~1 be convinced by this speech and that she best-reply accordingly.
\end{remark}

\subsection{The main result and proof}
\label{sec:dekel:result}

\begin{proposition}
	\label{proposition:intuitive_dekel}
	Consider the two-period Nash $S$-demand game with frontier $f$ and discount factors $\delta_1$ and $\delta_2$. Assume that $S$ is finite with $\min S > 0$ and $\max S < 1$, and that $\delta_1 \notin S/S$ and $\delta_2 \notin f(S)/f(S)$.%
		\footnote{Given sets $A,B \subseteq (0,1)$, $A/B \coloneqq \{ a/b : a \in A, b \in B \}$ and $f(A) \coloneqq \{ f(a) : a \in A \}$.}
	Fix an arbitrary Pareto-efficient payoff pair $(u,f(u))$, where $u \in S$. There exists a subgame-perfect equilibrium which satisfies the intuitive criterion and induces payoffs $(u,f(u))$ if, and only if, $u > \delta_1 \max S$ and $f(u) > \delta_2 f(\min S)$.
\end{proposition}

\Cref{proposition:intuitive_dekel} is a version of Dekel's (\citeyear{Dekel1990}) main result. The assumptions are the same. The difference is in the formalisation of `forward induction': his result has `Kohlberg--Mertens stable outcome' in place of `subgame-perfect equilibrium that satisfies the intuitive criterion'.%
	\footnote{A second difference is that his statement has `$u > \delta_1$ and $f(u) > \delta_2$' in place of `$u > \delta_1 \max S$ and $f(u) > \delta_2 f(\min S)$', but this is only a typo.}

The discount-factor assumption `$\delta_1 \notin S/S$ and $\delta_2 \notin f(S)/f(S)$' rules out scenarios in which a player is indifferent between suggestion $s$ today and suggestion $s'$ tomorrow, for some $s,s' \in S$. The role of this assumption will be clear in the proof below. It is obviously a generic property, since for any given finite $S$, the sets $S/S$ and $f(S)/f(S)$ have Lebesgue measure zero.

The finiteness of $S$ plays no role per se in the proof below: $S$ could be any subset of $(0,1)$, with three caveats. Firstly, the discount-factor assumption implicitly constrains $S$, and if $S$ is not finite then the discount-factor assumption need not be generic. Secondly, if $\inf S \notin S$ or $\sup S \notin S$ then the statement and proof must be adjusted slightly. Thirdly, the measure-theoretic niceties required to speak of `conjectures $\mu \in \Delta(S)$' must be dealt with somehow (e.g. by assuming that $S$ is Borel).

\begin{proof}
	Fix a Pareto-efficient payoff pair $(u,f(u))$, where $u \in S$. Obviously there exist pure-strategy subgame-perfect equilibria which induce payoffs $(u,f(u))$; all of these have the form $\bigl( (u,t_1^*), (u,t_2^*) \bigr)$, for some $t_1^*,t_2^* : S \to S$. The question is whether any of these satisfy the intuitive criterion.

	Consider any such equilibrium $\sigma^* = \bigl( (u,t_1^*), (u,t_2^*) \bigr)$. Evidently a player-1 deviation $(s_1,t_1)$ with $s_1>u$ is $\sigma^*$-equilibrium-dominated if and only if $\delta_1 t_1(u) < u$, since the best-case scenario for this deviation is that player~2's period-2 suggestion is compatible with $t_1(u)$, in which case player~1 earns a payoff of $\delta_1 t_1(u)$, which is strictly worse than $u$ if and only if $\delta_1 t_1(u) < u$. This shows that for any $s>u$, we have
	\begin{equation*}
		\Sigma_1(\sigma^*,s) = \left\{ (s_1,t_1) \in S \times S^S : \text{$s_1=s$ and $\delta_1 t_1(u) \geq u$} \right\} .
	\end{equation*}

	It follows that if $u > \delta_1 \max S$, then for any equilibrium $\sigma^* = \bigl( (u,t_1^*), (u,t_2^*) \bigr)$ and any $s>u$, $\Sigma_1(\sigma^*,s)$ is empty. On the other hand, if $u \leq \delta_1 \max S$, then for any equilibrium $\sigma^* = \bigl( (u,t_1^*), (u,t_2^*) \bigr)$ and any $s>u$, $\Sigma_1(\sigma^*,s)$ is non-empty: in particular, any player-1 strategy $(s_1,t_1)$ such that $s_1=s$ and $t_1(u)=\max S$ belongs to $\Sigma_1(\sigma^*,s)$ in this case.

	Similarly, for any equilibrium $\sigma^* = \bigl( (u,t_1^*), (u,t_2^*) \bigr)$ and any $s<u$,
	\begin{equation*}
		\Sigma_2(\sigma^*,s) = \left\{ (s_2,t_2) \in S \times S^S : \text{$s_2=s$ and $\delta_2 f(t_2(u)) \geq f(u)$} \right\} ,
	\end{equation*}
	implying that $\Sigma_2(\sigma^*,s)$ is empty if and only if $f(u) > \delta_2 f(\min S)$.

	Now, suppose that $u > \delta_1 \max S$ and $f(u) > \delta_2 f(\min S)$. Then any equilibrium $\sigma^* = \bigl( (u,t_1^*), (u,t_2^*) \bigr)$ satisfies the intuitive criterion vacuously, since every relevant deviation of either player is equilibrium-dominated (so $\Sigma_1(\sigma^*,s) = \varnothing$ for each $s>u$ and $\Sigma_2(\sigma^*,s) = \varnothing$ for each $s<u$).

	Suppose instead that either $u \leq \delta_1 \max S$ or $f(u) \leq \delta_2 f(\min S)$; for concreteness, assume the former (the latter case is similar). Suppose toward a contradiction that there is an equilibrium $\sigma^* = \bigl( (u,t_1^*), (u,t_2^*) \bigr)$ which satisfies the intuitive criterion. Then for each $s>u$, since $\Sigma_1(\sigma^*,s)$ is non-empty, player~2's period-2 suggestion $t_2^*(s)$ must be a best reply to some conjecture $\mu \in \Delta(S)$ supported on
	\begin{equation*}
		\left\{ \widehat{s}_1 \in S :
		\delta_1 \widehat{s}_1 \geq u \right\}
		= \left\{ \widehat{s}_1 \in S :
		\delta_1 \widehat{s}_1 > u \right\} ,
	\end{equation*}
	where the equality holds since $u \in S$ and $\delta_1 \notin S/S$. Evidently player~2's payoff under $\mu$ is zero for any $\widehat{s}_2 \leq u/\delta_1$ in $S$ and is strictly positive for at least one $\widehat{s}_2 > u/\delta_1$ in $S$ (e.g. $\widehat{s}_2 = \max S$, as $u/\delta_1 < \max S < 1$). Hence $t_2^*(s) > u/\delta_1$. But then player~1 has a profitable deviation: any strategy $(s_1,t_1)$ such that $s_1>u$ (e.g. $s_1 = \max S$) and $t_1(u) = t_2^*(s_1)$ earns her a payoff of $\delta_1 t_2^*(s_1) > \delta_1 \times u/\delta_1 = u$, contradicting the supposition that $\sigma^*$ is a subgame-perfect equilibrium.
\end{proof}

\subsection{Existence}
\label{sec:dekel:existence}

There is a second part of Dekel's main result, which asserts that a forward-induction-compatible equilibrium exists (even when there isn't one which is Pareto-efficient). In order to state an intuitive-criterion version of this result, we must first extend the definitions of equilibrium dominance and the intuitive criterion given in \cref{sec:dekel:intuitive} above to cover (at least some) non-Pareto-efficient equilibria. We shall content ourselves with a definition which covers equilibria $\sigma^* = \bigl( (s_1^*,t_1^*), (s_2^*,t_2^*) \bigr)$ in which a frontier agreement is reached \emph{in period~2,} i.e. $s_1^* > s_2^*$ and $t_1^*(s_2^*)=\widehat{s}=t_2^*(s_1^*)$ for some $\widehat{s} \in S$.%
	\footnote{I am not (yet) claiming that this class of equilibria is non-empty.}

\begin{definition}
	\label{definition:eqm_dom_delay}
	Consider the two-period Nash $S$-demand game with frontier $f$ and discount factors $\delta_1$ and $\delta_2$. Let $\sigma^* = \bigl( (s_1^*,t_1^*), (s_2^*,t_2^*) \bigr)$ be a subgame-perfect equilibrium with $s_1^* > s_2^*$ and $t_1^*(s_2^*)=t_2^*(s_1^*)=\widehat{s} \in S$. An alternative strategy $(s_1,t_1)$ of player~1 is \emph{$\sigma^*$-equilibrium-dominated} if and only if either (i)~$s_1 \leq s_2^*$ and $s_1 < \delta_1 \widehat{s}$ or (ii)~$s_1>s_2^*$ and $\delta_1 t_1(s_2^*) < \delta_1 \widehat{s}$. Similarly, an alternative strategy $(s_2,t_2)$ of player~2 is \emph{$\sigma^*$-equilibrium-dominated} if and only if either (i)~$s_2 \geq s_1^*$ and $f(s_2) < \delta_2 f(\widehat{s})$ or (ii)~$s_2<s_1^*$ and $\delta_2 f(t_2(s_1^*)) < \delta_2 f(\widehat{s})$.
\end{definition}

The definition says that a deviation $(s_1,t_1)$ of player~1 is equilibrium-dominated if and only if no matter how player~2 responds (in period~2) to the deviation, the payoff earned by player~1 is strictly lower than her equilibrium payoff $\delta_1 \widehat{s}$. There are two kinds of equilibrium-dominated strategy: (i)~those which force a period-1 agreement on terms worse (even after accounting for the cost of delay) than the equilibrium period-2 agreement, and (ii)~those which preclude a period-1 agreement but then suggest terms in period~2 which are less favourable than the equilibrium terms.

The intuitive criterion is defined as before:

\begin{definition}
	\label{definition:intuitive_delay}
	Consider the two-period Nash $S$-demand game with frontier $f$ and discount factors $\delta_1$ and $\delta_2$. Let $\sigma^* = \bigl( (s_1^*,t_1^*), (s_2^*,t_2^*) \bigr)$ be a subgame-perfect equilibrium with $s_1^* > s_2^*$ and $t_1^*(s_2^*)=t_2^*(s_1^*)=\widehat{s} \in S$.
	For each $i \in \{1,2\}$ and $s \in S$, let $\Sigma_i'(\sigma^*,s)$ denote the set of all strategies $(s_i,t_i)$ of player~$i$ which satisfy $s_i=s$ and are \emph{not} $\sigma^*$-equilibrium-dominated.
	The equilibrium $\sigma^*$ satisfies the \emph{intuitive criterion} if and only if
	\begin{itemize}
	
		\item for any $s>s_2^*$ such that $\Sigma_1'(\sigma^*,s)$ is non-empty, $t_2^*(s)$ is a best reply (in the subgame following $(s,s_2^*)$ having been played in period~1) to some conjecture $\mu^s \in \Delta(S)$ that is supported on actions $\widehat{s}_1 \in S$ such that $t_1(s_2^*) = \widehat{s}_1$ for some $(s,t_1) \in \Sigma_1'(\sigma^*,s)$, and
	
		\item for any $s<s_1^*$ such that $\Sigma_2'(\sigma^*,s)$ is non-empty, $t_1^*(s)$ is a best reply (in the subgame following $(s_1^*,s)$ having been played in period~1) to some conjecture $\mu^s \in \Delta(S)$ that is supported on actions $\widehat{s}_2 \in S$ such that $t_2(s_1^*) = \widehat{s}_2$ for some $(s,t_2) \in \Sigma_2'(\sigma^*,s)$.
	
	\end{itemize}
\end{definition}

\begin{observation}
	\label{observation:intuitive_delay_simple}
	Fix any equilibrium $\sigma^* = \bigl( (s_1^*,t_1^*), (s_2^*,t_2^*) \bigr)$ with $s_1^* > s_2^*$ and $t_1^*(s_2^*)=t_2^*(s_1^*)=\widehat{s} \in S$. Observe that for any $s > s_2^*$,
	\begin{equation*}
		\Sigma_1'(\sigma^*,s)
		= \left\{ (s_1,t_1) \in S \times S^S :
		\text{$s_1=s$ and $t_1(s_2^*) \geq \widehat{s}$} \right\}
		\neq \varnothing ,
	\end{equation*}
	and that for any $s < s_1^*$,
	\begin{equation*}
		\Sigma_2'(\sigma^*,s)
		= \left\{ (s_2,t_2) \in S \times S^S :
		\text{$s_2=s$ and $t_2(s_1^*) \leq \widehat{s}$} \right\}
		\neq \varnothing .
	\end{equation*}
	It follows that $\sigma^*$ satisfies the intuitive criterion if $t_2^*(s) \geq \widehat{s}$ for each $s > s_2^*$ and $t_1^*(s) \leq \widehat{s}$ for each $s < s_1^*$.
\end{observation}

\begin{proposition}
	\label{proposition:intuitive_dekel_exists}
	Consider the two-period Nash $S$-demand game with frontier $f$ and discount factors $\delta_1$ and $\delta_2$. Assume that there is an $\widehat{s} \in S$ such that $\inf S < \delta_1 \widehat{s}$ and $f(\sup S) < \delta_2 f(\widehat{s})$. Then there exists at least one subgame-perfect equilibrium which satisfies the intuitive criterion.
\end{proposition}

\Cref{proposition:intuitive_dekel_exists} assures us that forward induction is not impossible to satisfy. Dekel's analogous result is that a Kohlberg--Mertens stable outcome exists under the hypotheses of \Cref{proposition:intuitive_dekel} above. The assumption in \Cref{proposition:intuitive_dekel_exists} is different from the hypotheses of \Cref{proposition:intuitive_dekel}. It is a weak assumption, because it holds if $S$ is rich enough: in particular, it holds if $\abs*{S} \geq 3$ and $\inf S$ and $\sup S$ are sufficiently close to $0$ and to $1$, respectively.

One implication of \Cref{proposition:intuitive_dekel,proposition:intuitive_dekel_exists}, taken together, is that if players are sufficiently patient, then forward induction predicts Pareto-inefficient play. This implication is emphasised by Dekel.

\begin{proof}
	By assumption, there exists an $\widehat{s} \in S$ such that $\inf S < \delta_1 \widehat{s}$ and $f(\sup S) < \delta_2 f(\widehat{s})$. Choose $s_2^*<s_1^*$ in $S$, with $s_2^*$ small enough that $s_2^* \leq \delta_1 \widehat{s}$ and $s_1^*$ large enough that $f(s_1^*) \leq \delta_2 f(\widehat{s})$. Define $t^* : S \to S$ by $t^*(s) \coloneqq \widehat{s}$ for each $s \in S$. The strategy profile $\sigma^* = \bigl( (s_1^*,t^*), (s_2^*,t^*) \bigr)$ is a subgame-perfect equilibrium, since each proper subgame is simply the Nash $S$-demand game, of which $\left(\widehat{s},\widehat{s}\right)$ is a Nash equilibrium, and since neither player strictly prefers to force a period-1 agreement: if player~1 deviates by suggesting $s_1 \leq s_2^*$ in period~1 then her payoff is $s_1 \leq s_2^* \leq \delta_1 \widehat{s}$, and if player~2 deviates by suggesting $s_2 \geq s_1^*$ in period~1 then her payoff is $f(s_2) \leq f(s_1^*) \leq \delta_2 f(\widehat{s})$. Since $t^*(s) = \widehat{s}$ for each $s \in S$, $\sigma^*$ satisfies the intuitive criterion by \Cref{observation:intuitive_delay_simple}.
\end{proof}

\section{Concluding thoughts}
\label{sec:concl}

It is tempting to view Dekel's (\citeyear{Dekel1990}) main result (and my intuitive-criterion variant of it) as a proof of concept, showing that modelling `signalling strength' in bargaining via complete-information forward induction is a promising approach. After all, the result makes a sharp and plausible prediction: an efficient bargain may be struck if players are not too patient, whereas if they are sufficiently patient then their incentive to signal strength precludes an efficient outcome.

Unfortunately, other considerations cast doubt on the viability of this approach. Complete-information forward induction is known to be delicate, and Dekel's final result illustrates this by showing how its predictions may wildly change when the model is modified, in particular by adding periods.

Dekel's example assumes three periods, binary suggestions $S=\{1/3,2/3\}$, a frontier $f$ such that $f(1/3)=2/3$ and $f(2/3)=1/3$, and equal discount factors $\delta_1=\delta_2 \notin S/S$. He shows that forward induction has starkly different implications than with two periods: both of the Pareto-efficient payoff pairs, $(1/3,f(1/3))$ and $(2/3,f(2/3))$, are Kohlberg--Mertens stable no matter how patient the players are. There is an intuitive-criterion version of this result.

The logic of this result is that when there are \emph{two} remaining periods, an unexpected rejection of the anticipated period-1 agreement is an ambiguous signal of intent.%
	\footnote{I expand here on Dekel's explanation (his pp.~305--6), using the intuitive criterion.}
In particular, consider an equilibrium which induces payoffs $(2/3,f(2/3))$, and assume that $\delta_1=\delta_2>1/2$. If player~2 unexpectedly rejects the anticipated period-1 agreement (by suggesting $1/3$), then player~1, applying forward-induction reasoning, should infer that player~2 intends to play hardball (suggesting $1/3$) also in period~2. (Else player~2 would be playing an equilibrium-dominated strategy.) But in deciding what to suggest in period~2, player~1 must also consider how player~2 would react if player~1 were again to play hardball in period~2 (by suggesting $2/3$): in that contingency, will player~2 play hardball for a third time (suggesting $1/3$), or will she conclude that her gambit has failed and fold (suggesting $2/3$)? Forward induction is silent on this question, and therefore allows player~1 to react by playing hardball in both periods~2 and 3. And if player~1 behaves in this way, then deviating to reject the anticipated period-1 agreement (by suggesting $1/3$ in period~1) is not a profitable deviation for player~2.

This negative finding tempers my optimism about the possibility of giving a fuller account of `signalling strength' in bargaining on the basis of complete-information forward induction. But I do not think that we should be overly discouraged: it is an example, which could conceivably turn out to be special.



\printbibliography[heading=bibintoc]

\end{document}

%% file: preamble.tex
\makeatletter
\renewcommand{\paragraph}{%
	\@startsection{paragraph}{4}%
	{\z@}{1.75ex \@plus 1ex \@minus .2ex}{-0.7em}%
	{\normalfont\normalsize\bfseries}%
}
\makeatother

\usepackage[T1]{fontenc}
\usepackage{lmodern}
\usepackage[utf8]{inputenc}

\usepackage[american,german,british]{babel}

\usepackage[activate={true,nocompatibility}]{microtype}

\usepackage{csquotes}

\usepackage[backend=biber,autolang=other,style=apa,maxcitenames=5,sortcites=false]{biblatex}
\DeclareLanguageMapping{british}{british-apa}
\DeclareLanguageMapping{american}{american-apa}
\usepackage{amsmath}
\usepackage{amssymb}
\usepackage{amsfonts}
\usepackage{amsthm}
\usepackage{mathtools}
\usepackage{stmaryrd}

\let\originalleft\left
\let\originalright\right
\renewcommand{\left}{\mathopen{}\mathclose\bgroup\originalleft}
\renewcommand{\right}{\aftergroup\egroup\originalright}

\usepackage{graphicx}
\usepackage{tikz,pgfplots}
\usetikzlibrary{shapes.multipart}
\usetikzlibrary{decorations.markings}

\usepackage[title]{appendix}

\usepackage{datetime}
\newdateformat{datestyle}{ {\THEDAY} \monthname[\THEMONTH] \THEYEAR }

\usepackage{enumerate}
\usepackage{enumitem}
\setlist[enumerate,1]{label=(\arabic*)}
\setlist[itemize,1]{label=--}
\setlist[itemize,2]{label=--}
\setlist[itemize,3]{label=--}
\setlist[itemize,4]{label=--}

\usepackage{xcolor}
\usepackage{verbatim}
\usepackage{gensymb}
\usepackage{rotating}
\usepackage{subcaption}
\usepackage{floatpag}
\floatpagestyle{plain}
\usepackage{marvosym}

\usepackage{hyphenat}
\theoremstyle{definition}

\newtheorem{proposition}{Proposition}
\newtheorem{remark}{Remark}
\newtheorem{observation}{Observation}
\newtheorem{definition}{Definition}

\newtheoremstyle{named}
	{\topsep}					
	{\topsep}					
	{}							
	{0pt}						
	{\bfseries}					
	{}							
	{5pt plus 1pt minus 1pt}	
	{\thmnote{#3}}				
\theoremstyle{named}

\usepackage{hyperref}
\hypersetup{pdfborder=0 0 0}

\usepackage[nameinlink]{cleveref}
\crefname{page}{p.}{pp.}
\crefname{equation}{equation}{equations}
\crefname{section}{section}{sections}
\crefname{subsection}{section}{sections}
\crefname{subsubsection}{section}{sections}
\crefname{appsec}{appendix}{appendices}
\crefname{supplsec}{supplemental appendix}{supplemental appendices}
\crefname{footnote}{footnote}{footnotes}
\crefname{figure}{figure}{figures}
\crefname{table}{table}{tables}
\crefname{theorem}{theorem}{theorems}
\crefname{proposition}{proposition}{propositions}
\crefname{lemma}{lemma}{lemmata}
\crefname{corollary}{corollary}{corollaries}
\crefname{remark}{remark}{remarks}
\crefname{observation}{observation}{observations}
\crefname{example}{example}{examples}
\crefname{fact}{fact}{facts}
\crefname{definition}{definition}{definitions}
\crefname{assumption}{assumption}{assumptions}
\crefname{exercise}{exercise}{exercises}
\crefname{notation}{notation}{notation}
\crefname{claim}{claim}{claims}
\crefname{conjecture}{conjecture}{conjectures}

\newcommand{\R}{\mathbf{R}}

\newcommand{\N}{\mathbf{N}}

\DeclarePairedDelimiter\abs{\lvert}{\rvert}

\makeatletter
\def\namedlabel#1#2{\begingroup
	#2%
	\def\@currentlabel{#2}%
	\phantomsection\label{#1}\endgroup
}
\makeatother

\makeatletter
\let\save@mathaccent\mathaccent
\newcommand*\if@single[3]{%
	\setbox0\hbox{${\mathaccent"0362{#1}}^H$}%
	\setbox2\hbox{${\mathaccent"0362{\kern0pt#1}}^H$}%
	\ifdim\ht0=\ht2 #3\else #2\fi
	}
\newcommand*\rel@kern[1]{\kern#1\dimexpr\macc@kerna}
\newcommand*\widebar[1]{\@ifnextchar^{{\wide@bar{#1}{0}}}{\wide@bar{#1}{1}}}
\newcommand*\wide@bar[2]{\if@single{#1}{\wide@bar@{#1}{#2}{1}}{\wide@bar@{#1}{#2}{2}}}
\newcommand*\wide@bar@[3]{%
	\begingroup
	\def\mathaccent##1##2{%
	  \let\mathaccent\save@mathaccent
	  \if#32 \let\macc@nucleus\first@char \fi
	  \setbox\z@\hbox{$\macc@style{\macc@nucleus}_{}$}%
	  \setbox\tw@\hbox{$\macc@style{\macc@nucleus}{}_{}$}%
	  \dimen@\wd\tw@
	  \advance\dimen@-\wd\z@
	  \divide\dimen@ 3
	  \@tempdima\wd\tw@
	  \advance\@tempdima-\scriptspace
	  \divide\@tempdima 10
	  \advance\dimen@-\@tempdima
	  \ifdim\dimen@>\z@ \dimen@0pt\fi
	  \rel@kern{0.6}\kern-\dimen@
	  \if#31
	    \overline{\rel@kern{-0.6}\kern\dimen@\macc@nucleus\rel@kern{0.4}\kern\dimen@}%
	    \advance\dimen@0.4\dimexpr\macc@kerna
	    \let\final@kern#2%
	    \ifdim\dimen@<\z@ \let\final@kern1\fi
	    \if\final@kern1 \kern-\dimen@\fi
	  \else
	    \overline{\rel@kern{-0.6}\kern\dimen@#1}%
	  \fi
	}%
	\macc@depth\@ne
	\let\math@bgroup\@empty \let\math@egroup\macc@set@skewchar
	\mathsurround\z@ \frozen@everymath{\mathgroup\macc@group\relax}%
	\macc@set@skewchar\relax
	\let\mathaccentV\macc@nested@a
	\if#31
	  \macc@nested@a\relax111{#1}%
	\else
	  \def\gobble@till@marker##1\endmarker{}%
	  \futurelet\first@char\gobble@till@marker#1\endmarker
	  \ifcat\noexpand\first@char A\else
	    \def\first@char{}%
	  \fi
	  \macc@nested@a\relax111{\first@char}%
	\fi
	\endgroup
}
\makeatother
